\documentclass[10pt,conference]{IEEEtran}

\IEEEoverridecommandlockouts

\RequirePackage[l2tabu, orthodox]{nag}

\usepackage[T1]{fontenc}
\usepackage[latin9]{inputenc}

\usepackage{tcolorbox}
\tcbuselibrary{skins}
\usepackage{dirtytalk}
\usepackage{algorithmic}
\usepackage{graphicx}
\usepackage{textcomp}
\usepackage{caption}
\usepackage{xcolor}
\usepackage{longtable}
\usepackage{booktabs}
\usepackage{multirow}
\usepackage{float}
\usepackage{soul}
\usepackage{balance}
\usepackage[group-separator={,},group-minimum-digits={3},
            output-decimal-marker={.},detect-all]{siunitx}
\usepackage{hyperref}
\hypersetup{
    colorlinks=true,
    linkcolor=blue,
    citecolor=blue,
    urlcolor=blue,
}
\usepackage[capitalize,noabbrev]{cleveref}
\usepackage{framed}
\usepackage{microtype}

\newtcolorbox{findingbox}[2][]{
    colback=gray!10!white,    %
    colframe=black,           %
    boxrule=0.5pt,            %
    arc=0pt,                  %
    left=6pt,right=6pt,top=6pt,bottom=6pt,
    fonttitle=\bfseries\small,
    title=#2,                 %
    #1
}

\newcommand{\mcr}{\textsc{MCR}}

\begin{document}
\title{History Matters: A Case Study of Group Review \\at Mozilla}

\author{
    \IEEEauthorblockN{Monica Daniella Homescu}
    \IEEEauthorblockA{
        \textit{University of Groningen} \\
                Groningen, The Netherlands \\
                monicahomescu@yahoo.com}

    \and

    \IEEEauthorblockN{Marco Castelluccio}
    \IEEEauthorblockA{
        \textit{Mozilla Corporation} \\
                London, UK \\
                mcastelluccio@mozilla.com}

    \and

    \IEEEauthorblockN{Gunnar Kudrjavets$^\ast$}
    \IEEEauthorblockA{
        \textit{Amazon Web Services} \\
                Seattle, WA 98109, USA \\
                gunnarku@amazon.com}
    \thanks{$^\ast$
    Conducting research is not related to Gunnar Kudrjavets' role at Amazon.com, Inc.
    All opinions and statements communicated in this paper are the author's own.}

    \and

    \IEEEauthorblockN{Ayushi Rastogi}
    \IEEEauthorblockA{
        \textit{University of Groningen} \\
                Groningen, The Netherlands \\
                a.rastogi@rug.nl}

}

\maketitle

\begin{abstract}
Modern Code Review is widely used to improve software quality, yet it remains unclear how review assignment practices influence regression risk.
Recent work at Mozilla Firefox found that group reviews, in which a reviewer is selected from a group, are associated with fewer regressions.
This study investigates the factors influencing the authors' choice between individual and group reviews and how that choice relates to regression.
We combine Phabricator code review and Bugzilla bug-tracking data from Mozilla Firefox (2008--2026) with a survey of Mozilla professionals for our analyses.

Our findings reinforce previous results: group review remains associated with an approximately five percent reduction in regression risk after controlling for factors at the author-, reviewer-, and component-level.
Authors' historical use of group review strongly predicts their current choices, while component-level history plays a similar role for first-time submitters.
Survey responses suggest these patterns reflect established practices, informed reviewer selection, and contextual factors such as automated group matching. Overall, review assignment reflects both individual experience and organizational conventions, underscoring the importance of understanding when and why teams adopt them.
\end{abstract}


\section{Introduction}
Modern Code Review (\mcr) is a lightweight, asynchronous practice in which developers evaluate code changes proposed by their peers before integrating them into an existing software system~\cite{sadowski2018modern, bacchelli2013expectations}.
Widely adopted as a software quality assurance technique, \mcr\ has attracted extensive research aimed at improving its effectiveness.
One prominent research direction focuses on identifying review practices and strategies that help detect defects and prevent regressions.

Prior research has extensively examined factors influencing code review outcomes~\cite{baysal2013influence, baum2016factors, fatima2019individual} and proposed techniques for identifying suitable expert reviewers~\cite{chouchen2021whoreview, asthana2019whodo, thongtanunam2015should}.
However, a recent study by Ku{\v c}era et al.~\cite{kucera2026group} at Mozilla Firefox found that regression likelihood depends not only on \emph{who} reviews a change, but also on \emph{how} the reviewer is selected.
Specifically, group review requests, in which a change is assigned to a group and its members decide who will review it, were associated with fewer regressions.
The authors ruled out several plausible explanations, including greater reviewer participation and differences in the characteristics of changes associated with each review model.
However, the underlying mechanism influencing the observed relationship between review assignment practice and regression risk remains unclear.
The growing adoption of generative \textsc{AI} for code generation further underscores the importance of identifying review strategies that help maintain and improve software quality.

This research aims to identify what leads an author to assign reviews to an individual or a group, and whether that choice is linked to regression.
Like prior work, this study investigates development activity in Mozilla Firefox.
Combining Phabricator code review data with Bugzilla defect-tracking data, we analyze review activity between 2008 and 2026~\cite{phabricatorwiki, bugzillaguide}.
We combine statistical causal inference techniques with a curated survey of Mozilla software developers to examine objective reality and experience, respectively.

Our findings reinforce Ku{\v c}era et al.'s results~\cite{kucera2026group}, showing that group review remains associated with a lower regression risk (approximately five percentage points) after controlling for revision-, author-, reviewer-, and component-level factors.
Authors' historical use of group review strongly predicts their current choice, while component-level history plays a similar role for first-time code authors.

Survey responses ($N=13$) show that experienced respondents reported deliberately selecting appropriate reviewers, consistent with the influence of historical practices.
However, group review decisions also reflect contextual factors, such as automated group matching and distribution of expertise in components.
Together, these findings suggest that individual experience and established team practices, not revision characteristics alone, shape review assignment.
Thus, understanding why and when teams adopt group review is essential to realizing its potential benefits.
The replication package provides the data and scripts~\cite{replicationpackage}.

\section{Background and Related Work}
\label{sec:2}

In this section, we explain the code review process at Mozilla and the main concepts such as revisions, review requests, and regressions.
We then present two areas of prior work that connect to the research questions.
The first area covers how reviewers are recommended for a change.
The second topic discusses which review-process factors are linked to post-release defects.
Finally, we discuss related research and identify the gaps this paper fills.

\subsection{The Mozilla Code Review Process}

Mozilla uses Phabricator as its code review platform~\cite{phabricatorwiki, phabricatorguide}.
In Phabricator, developers submit proposed code changes, called \emph{revisions}, before merging them into the codebase.
Each revision goes through a review process in which the authors create \emph{review requests} to assign one or more reviewers.
Based on the feedback they receive, authors can submit updated versions of their changes, known as \emph{diffs}.
Each diff is associated with \emph{changesets}.
A changeset represents the specific file-level changes made, including the number of lines added or removed in each file.
Throughout the process, reviewers and authors can leave comments on specific fragments of the code.
Every action taken on a revision, such as accepting, rejecting, or resigning, is recorded as a \emph{transaction}~\cite{transactions}.
A revision is considered published once it has been accepted and \emph{landed} (committed, merged) into the codebase.
Otherwise, its status reflects where it is in the process, such as \say{needs-review} if it is still waiting for a reviewer, \say{needs-revision} if changes were requested, or \say{abandoned} if the author decided not to continue with it.

Three types of reviewers can be assigned to a revision.
The standard type is an individual review request, where the author directly picks a specific contributor to review their changes.
In a group review request, the revision is assigned to an established team rather than a specific person.
The group as a whole is responsible for the review.
Any member can choose to respond to the request~\cite{reviews}.
Mozilla introduced rotating group reviews more recently~\cite{mozilla2026rotation}.
They work similarly to standard groups, but a rotation schedule decides which member is responsible for incoming reviews, making accountability clearer.

Revisions in the Phabricator are linked to defects in Bugzilla~\cite{bugzillaguide, firefoxbugs}.
Bugzilla is Mozilla's bug tracking system.
Regression occurs when a landed revision unintentionally breaks functionality that previously worked~\cite {regressions}.
When a regression is discovered and its root cause is found, the defect is linked in Bugzilla to the revision that caused it.
Within Mozilla, the regression count is considered an important measure of code review quality because it indicates whether the review process effectively caught potential problems~\cite{kucera2026group}.

\subsection{Reviewer Recommendation}

Several studies have explored possible ways to identify the appropriate reviewers for a code change~\cite{thongtanunam2015should,fejzer2018profile,zanjani2015automatically,xia2015should,ouni2016search,chouchen2021whoreview,asthana2019whodo,rigby2011understanding}.
\Cref{tab:reviewer_selection} summarizes the studies and the factors that they consider when recommending reviewers.
Studies that use \textsc{AI}-assisted tooling for code reviews are orthogonal and are not the focus of this research.

{RevFinder} works by comparing the paths to files in a new change to the files that each candidate reviewer has reviewed~\cite{thongtanunam2015should}.
Fejzer et al. use a similar approach by building a profile of each reviewer over time, giving less importance to older reviews~\cite{fejzer2018profile}.
{cHRev} argues that file history might be limiting and additionally considers factors such as how many comments a reviewer left and how recently they were active~\cite{zanjani2015automatically}.
{\textsc{TIE}} combines the file path approach with text mining on the review description to identify reviewers who are familiar with both the files being changed and the type of change being made~\cite{xia2015should}.

Other studies explore factors that go beyond expertise.
{RevRec} takes into account the collaboration history between the author and a potential reviewer~\cite{ouni2016search}.
{WhoReview} and {WhoDo} both consider the reviewer's current workload, addressing the issue of experienced developers being assigned a disproportionate number of reviews~\cite{chouchen2021whoreview, asthana2019whodo}.

Rather than proposing a recommendation tool, Rigby and Storey study reviewer selection in open-source projects where changes are broadcast to a mailing list, and developers volunteer to review them~\cite{rigby2011understanding}.
They find that developers are more likely to review the changes if they have worked on the affected files before or consider themselves responsible for that specific area.

\begin{table}[h!]
\centering
\caption{Factors considered for reviewer recommendation in \mcr\ research.}
\label{tab:reviewer_selection}
\begin{tabular}{p{2.5cm}p{4.8cm}}
\toprule
\textbf{Study} & \textbf{Factors} \\
\midrule
RevFinder~\cite{thongtanunam2015should} & $\bullet$ File path similarity to previously reviewed files. \\
\cmidrule{2-2}
Fejzer et al.~\cite{fejzer2018profile} &
$\bullet$ Reviewer profile built from past reviewed file paths. \\
& $\bullet$ Recency-weighted review history. \\
\cmidrule{2-2}
cHRev~\cite{zanjani2015automatically} &
$\bullet$ Comment frequency per file. \\
& $\bullet$ Number of workdays spent reviewing a file. \\
& $\bullet$ Recency of review comments. \\
\cmidrule{2-2}
TIE~\cite{xia2015should} &
$\bullet$ File path similarity. \\
& $\bullet$ Content of review description. \\
& $\bullet$ Recency of reviews. \\
\cmidrule{2-2}
RevRec~\cite{ouni2016search} &
$\bullet$ File path similarity. \\
& $\bullet$ Comment frequency and recency. \\
& $\bullet$ Author-reviewer collaboration history. \\
\cmidrule{2-2}
WhoReview~\cite{chouchen2021whoreview} &
$\bullet$ File path similarity. \\
& $\bullet$ Comment frequency and recency. \\
& $\bullet$ Author-reviewer collaboration history. \\
& $\bullet$ Reviewer workload. \\
\cmidrule{2-2}
WhoDo~\cite{asthana2019whodo} &
$\bullet$ Authorship history. \\
& $\bullet$ Reviewing history. \\
& $\bullet$ Reviewer workload. \\
\cmidrule{2-2}
Rigby \& Storey~\cite{rigby2011understanding} &
$\bullet$ Area of expertise and interest. \\
& $\bullet$ Code ownership.  \\
\bottomrule
\end{tabular}
\end{table}

\subsection{Post-Release Defects in Reviewed Code}

Beyond reviewer selection, research has also examined which review-process properties are associated with post-release defects.
These studies collect data from code repositories, defect reports, and review tools. Previous research uses methods such as the \textsc{SZZ} algorithm to identify which code changes later introduced bugs~\cite{da2016framework}.
Most of the studied systems are large open-source projects:
McIntosh et al.~\cite{mcintosh2014impact} study {Qt}, \textsc{VTK} and \textsc{ITK} using {Gerrit},
Kononenko et al.~\cite{kononenko2015investigating} and An et al.~\cite{an2018did} study Mozilla Firefox using Bugzilla,
and Thongtanunam et al.~\cite{thongtanunam2015investigating, thongtanunam2016revisiting, thongtanunam2020review} study {Qt} and {OpenStack} using {Gerrit}.
In contrast, Shimagaki et al.~\cite{shimagaki2016study} analyze a closed-source Sony Mobile project.
\Cref{tab:factors} shows the factors these studies considered.

One consistent finding is that patches with less rigorous reviews tend to have more post-release defects.
McIntosh et al.~\cite{mcintosh2014impact} show that low review coverage and low participation are linked to more defects, and similar results are found across Mozilla and Qt~\cite{kononenko2015investigating, thongtanunam2015investigating}.
Experience also plays a role, with patches being more defect-prone when both the author and the reviewer have little experience~\cite{thongtanunam2016revisiting}.
In the proprietary setting of the Sony Mobile project, Shimagaki et al. find that standard metrics such as review coverage (the proportion of changes that are reviewed) and participation are not as important~\cite{shimagaki2016study}.
In their case, what matters more is how much of the code Sony Mobile engineers actually wrote and reviewed, since much of their codebase comes from external sources like Android and Qualcomm that are not reviewed internally.
Thongtanunam and Hassan also find a small association between defect outcomes and social dynamics in the review, such as reviewers agreeing with earlier reviewers rather than evaluating the change independently~\cite{thongtanunam2020review}.

\begin{table}[h!]
\centering
\caption{Factors studied for their influence on the likelihood of post-release defects in reviewed code.}
\label{tab:factors}
\begin{tabular}{p{2cm}p{5cm}}
\toprule
\textbf{Category} & \textbf{Factor} \\
\midrule
\multirow{6}{1.5cm}{Component context}
& Age of files~\cite{thongtanunam2020review}. \\
\cmidrule{2-2}
& Component LOC~\cite{mcintosh2014impact, shimagaki2016study, thongtanunam2016revisiting, thongtanunam2020review, an2018did}. \\
\cmidrule{2-2}
& Cyclomatic complexity~\cite{mcintosh2014impact, thongtanunam2020review, an2018did}. \\
\cmidrule{2-2}
& Prior defects~\cite{mcintosh2014impact, shimagaki2016study, thongtanunam2015investigating, thongtanunam2020review}. \\
\cmidrule{2-2}
& Number of contributors~\cite{mcintosh2014impact, shimagaki2016study, thongtanunam2016revisiting, thongtanunam2020review}. \\
\cmidrule{2-2}
& Internal versus external contributors~\cite{shimagaki2016study}. \\
\midrule
\multirow{2}{1.5cm}{Author characteristics}
& Authoring experience~\cite{kononenko2015investigating, thongtanunam2020review}. \\
\cmidrule{2-2}
& Author ownership~\cite{mcintosh2014impact, shimagaki2016study, thongtanunam2020review}. \\
\midrule
\multirow{4}{1.5cm}{Reviewer characteristics}
& Reviewing experience~\cite{kononenko2015investigating, thongtanunam2020review}. \\
\cmidrule{2-2}
& Authoring experience~\cite{thongtanunam2020review}. \\
\cmidrule{2-2}
& Workload~\cite{kononenko2015investigating}. \\
\cmidrule{2-2}
& Discussion involvement~\cite{thongtanunam2020review}. \\
\midrule
\multirow{6}{1.5cm}{Patch size and scope}
& Code churn~\cite{mcintosh2014impact, shimagaki2016study, thongtanunam2015investigating, thongtanunam2016revisiting, kononenko2015investigating, thongtanunam2020review, an2018did}. \\
\cmidrule{2-2}
& Files modified~\cite{kononenko2015investigating, thongtanunam2020review, an2018did}. \\
\cmidrule{2-2}
& Change entropy~\cite{mcintosh2014impact, shimagaki2016study, thongtanunam2016revisiting, thongtanunam2020review}. \\
\cmidrule{2-2}
& Description length~\cite{thongtanunam2020review}. \\
\cmidrule{2-2}
& Bug-fixing patch~\cite{kononenko2015investigating, thongtanunam2020review}. \\
\cmidrule{2-2}
& Bug priority/severity~\cite{kononenko2015investigating}. \\
\midrule
\multirow{12}{1.5cm}{Review process}
& Review speed~\cite{mcintosh2014impact, kononenko2015investigating, thongtanunam2015investigating}. \\
\cmidrule{2-2}
& Response delay~\cite{thongtanunam2015investigating, an2018did}. \\
\cmidrule{2-2}
& Duration~\cite{thongtanunam2015investigating, thongtanunam2020review, an2018did}. \\
\cmidrule{2-2}
& Patch iterations~\cite{thongtanunam2015investigating, an2018did}. \\
\cmidrule{2-2}
& Number of reviewers~\cite{kononenko2015investigating, thongtanunam2015investigating, thongtanunam2020review, an2018did}. \\
\cmidrule{2-2}
& Number of author comments~\cite{kononenko2015investigating}. \\
\cmidrule{2-2}
& Number of reviewer comments~\cite{kononenko2015investigating, thongtanunam2015investigating, thongtanunam2020review, an2018did}. \\
\cmidrule{2-2}
& Lack of reviewer feedback~\cite{mcintosh2014impact, thongtanunam2015investigating}. \\
\cmidrule{2-2}
& Review agreement~\cite{thongtanunam2020review}. \\
\cmidrule{2-2}
& Review disagreement~\cite{thongtanunam2015investigating, an2018did}. \\
\cmidrule{2-2}
& Vote conformity~\cite{thongtanunam2020review}. \\
\cmidrule{2-2}
& Prior author-reviewer relationship~\cite{thongtanunam2020review}. \\
\bottomrule
\end{tabular}
\end{table}

\subsection{Review Assignment Strategy and Defects}

Ku{\v c}era et al. study the relationship between reviewer assignment strategy: individual versus group, and code review outcomes in the Mozilla Firefox project using Phabricator data~\cite{kucera2026group}.
They find that revisions assigned to group reviewers are less likely to introduce post-release regressions than those assigned to individual reviewers. Their study explores several explanations, including higher reviewer count in group reviews and possible relations to the software change type, but nothing explains the observed pattern.

Their study does not address what drives the initial code review assignment decision.
If the type of reviewer is associated with the revision or author characteristics that also influence the likelihood of regression, failing to account for these factors may confound the observed relationship between the assignment type and regressions.

Building on their work, we address this gap by investigating the factors associated with authors' choice of reviewer type.
We investigate the relationship between reviewer assignment type and regression likelihood while controlling for a broader set of potential confounders, including author experience, reviewer characteristics, revision attributes, and component history.

\section{Methodology}
\label{sec:3}

\begin{figure}[h!]
    \centering
    \includegraphics[width=\columnwidth]{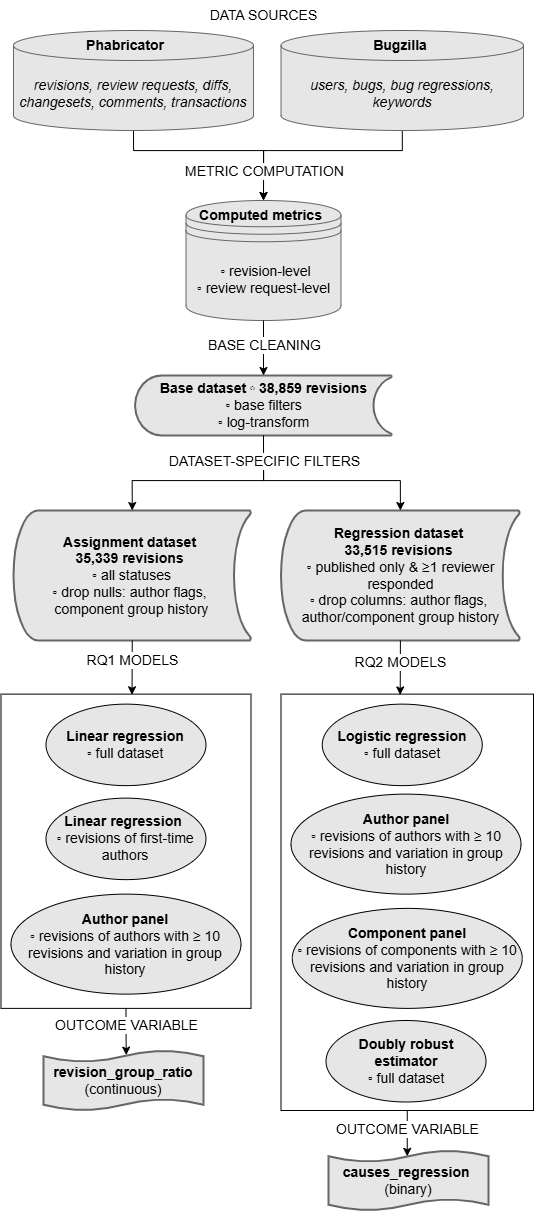}
    \caption{Analysis framework.}
    \label{fig:framework}
\end{figure}

\Cref{fig:framework} gives an overview of the analysis framework we used to address the research questions.

\subsection{Research Questions and Hypotheses}

The previous work has found that group-assigned revisions are less likely to introduce regressions~\cite{kucera2026group}.
The reason for this inference is not clear.
Because the author chooses the assignment type rather than assigning it at random, that choice might depend on the revision, the author, or the component involved.
These are the same kinds of factors that earlier studies link to regressions, so reviewer type and regression outcomes could be connected through them.
If so, the lower regression rate for group-assigned revisions might reflect the revisions themselves rather than the review.
As a result, this study examines both sides of the decision: what leads an author to assign a revision to an individual or a group, and whether the choice is linked to regression likelihood.

\subsubsection{RQ1: What factors influence an author's choice of reviewer type in the Firefox codebase?}

We investigate the following hypotheses:

\begin{itemize}
    \item
    \textbf{H1}: \emph{More experienced authors are more likely to assign individual reviewers, while less experienced authors rely more on group assignments}.
    For authors without a mentor, Mozilla's guidelines suggest requesting review from a group first and only otherwise looking through the history of the changed files to find a specific person~\cite{reviews}.
    The group is therefore the more direct option for a newer author.
    Identifying a specific individual requires greater familiarity with the area, which authors are more likely to have as they gain experience.

    \item
    \textbf{H2}: \emph{Larger and more complex revisions are more likely to be assigned to group reviewers}.
    When a change touches many parts of the code, it is often unclear which single reviewer is most suitable.
    Group review has been suggested as useful when it is ambiguous who should review a change, which may make it a more common choice for these revisions~\cite{kucera2026group}.

    \item

    \textbf{H3}: \emph{Authors and components that have historically favoured group reviews are more likely to keep doing so}.
    Reviewer selection has been shown to depend on an author's past collaborations and review relationships.
    That finding suggests authors tend to repeat the patterns they have used before~\cite{ouni2016search, chouchen2021whoreview}.
    If an author has no history of their own, the choice might reflect what is common in the component.
\end{itemize}

\subsubsection{RQ2: Is the choice of reviewer type associated with the likelihood of a revision introducing a regression?}

\begin{itemize}
    \item
    \textbf{H4}: \emph{Revisions assigned to group reviewers are less likely to introduce a regression, even after controlling for revision, author, reviewer, and component characteristics}~\cite{kucera2026group}.
    Our control variables are informed by prior research on post-release defects (\Cref{tab:factors}) and include revision size, author experience, component defect history, and reviewer characteristics, such as workload and engagement. This distinguishes our approach from Ku{\v c}era et al., who control for factors known to influence code review velocity rather than post-release defects~\cite{kucera2026group}.

\end{itemize}

\subsection{Datasets}
\label{datasets}

The study combines data from two different data sources.
The first source is the Phabricator metrics database containing code review data.
We extract \emph{revisions}, \emph{diffs}, \emph{review requests}, \emph{changesets}, \emph{comments}, and \emph{transactions} from there.
The second source is the Bugzilla metrics database containing bug tracking data.
We query data on \emph{users}, \emph{bugs}, \emph{bug regressions}, and \emph{keywords}.
We filtered the data to revisions targeting the Firefox repository, covering the period from September 26, 2018 to April 6, 2026.

The raw revision table contains \num{42807} revisions from \num{851} unique authors.
The revisions have seven possible statuses:
    \say{published} (\num{35263}),
    \say{abandoned} (\num{3930}),
    \say{accepted} (\num{1206}),
    \say{changes-planned} (\num{1080}),
    \say{needs-review} (\num{860}),
    \say{needs-revision} (\num{458}),
    and \say{draft} (\num{10}).
The review request table contains \num{87640} entries corresponding to \num{39881} unique revisions, with \num{634} unique reviewers assigned.
The different review statuses are
    \say{accepted,}
    \say{added,}
    \say{blocking,}
    \say{rejected,}
    and \say{resigned.}
From these review requests, \num{52292} (\qty{59.7}{\percent}) were assigned to individual reviewers and \num{35348} (\qty{40.3}{\percent}) to group reviewers.
A total of \num{34358} review requests were for standard groups and \num{990} for rotating groups.

\subsection{Metrics}
Our choice of metrics is computed at two levels of abstraction: a revision as a whole, and at a review request level.
A revision can be associated with multiple review requests, indicative of a one-to-many relationship.
For example, author's experience is computed at the revision level, while a reviewer workload is computed for a review request.

The metrics we use are inspired by the literature on factors influencing post-release defects in code review.
Refer to \Cref{tab:factors} for details.
Examples include author experience~\cite{thongtanunam2020review} and reviewer workload~\cite{kononenko2015investigating}.
We also include metrics specific to Mozilla context.
Examples include the author's status as staff or contributor and the group reviews ratio per author.
These metrics are inferred from data derived from Phabricator: \emph{revision} and \emph{review requests} tables.

We capture the following revision-level metrics:

\begin{enumerate}
    \item \textbf{Review type ratio}: for \textsc{RQ1}, the fraction of all review requests for a revision, as an indication of author preference for review.
    For \textsc{RQ2}, we use a refined variant of the above, considering only review requests where a reviewer formally accepts or rejects a revision.
    \item \textbf{Review type history}: author-level history, defined as the fraction of an author's previous reviews that use group review, and component-level history, defined as the fraction of previous revisions in the same component that use group review.
    \item \textbf{Author information}: staff status, trusted contributor, or a new user.
    \item \textbf{Revision effort}: estimated based on the number of diffs submitted, the number of distinct files modified, the total lines of code added and removed, the number of review comments received, and whether the revision was part of a stack.
    \item \textbf{Bug context}: the type linked to the revision (e.g., defect, task, and enhancement) and comment count.
    \item \textbf{Regression links}: whether the revision introduced the regression and whether the revision was created to fix a known regression.
    \item \textbf{Component history}: prior revision count linked to defects and regression.
\end{enumerate}

For review requests, we collect the following metrics:

\begin{enumerate}
    \item \textbf{Reviewer identity}: who reviews the code.
    \item \textbf{Reviewer activity}: overall review request count assigned before the current request, as well as the actual activity in terms of accepted review count and comment count.
    \item \textbf{Reviewer experience}: fraction of files they previously reviewed and experience specific to the revision, as the average review count on referenced files before the current request.
    \item \textbf{Author-reviewer collaboration}: total review count and
the fraction of accepted reviews.
    \item \textbf{Reviewer workload}: the pending review request count at the time of the current
review request.
\end{enumerate}

\subsection{Data Cleaning and Validation}

The raw revision table consists of \num{42807} revisions.
We apply several filters to remove revisions irrelevant to the analysis.
This results in \num{38859} revisions (\qty{91}{\percent} of the original set).
We removed \num{11} revisions with no files modified since they do not represent a typical code review.
We excluded \num{2919} revisions with no review requests, since we focus on review assignment.
We removed \num{575} revisions that had no linked bug, relevant to identify post-review defects.
We also removed submissions from the \emph{update-bot}, which includes \num{437} revisions and \num{39} review requests.
We dropped six group review requests for which we could not identify the reviewer.
We log-transformed skewed numeric scores, such as lines of code and files modified, with a long right tail.

Two main datasets were derived from this base.
The first is the \emph{assignment dataset}, used to study what factors influence the author's choice of review type.
Revisions where the author status flags (\num{2576}), the author review history (\num{631}), or the component review history (\num{313}) were \texttt{NULL} were dropped, since these are required as predictors in the assignment models, resulting in \num{35339} revisions.

The second is the \emph{regression dataset}, used to study the effect of review type on regression likelihood.
It was limited to only published revisions since unpublished revisions were never merged and could not have introduced a regression.
Additionally, we kept only revisions where at least one reviewer formally accepted or rejected, since only these revisions allow us to observe the actual impact of review assignment type.
Applying that filter removed \num{81} revisions where this ratio was null.
The filtering process resulted in \num{33515} revisions.

\subsection{Analysis Models}
We took two directions for our analysis.
The first focused on the review assignment decision, the second on its effect on regression likelihood.
Since code review authors do not assign reviewer types randomly, group and individual reviews are not directly comparable.
Any observed differences could reflect other factors than the effect of the assignment type itself.
To address this, we draw on the causal inference framework described in Hern{\'a}n and Robins~\cite{hernan2020causal} and follow practical guidance from Facure~\cite{facure2022causal}.
We treat the problem as a quasi-experiment where statistical methods are used to control for confounding factors.

One practical consideration is that rotating group reviews make up only a small fraction of all assignments, so keeping them as a separate category would not give enough data to draw reliable conclusions.
Standard and rotating group reviews are therefore combined into a single category in the models.

\begin{table*}[!t]
    \centering
    \caption{Survey questions for software professionals at Mozilla.}
    \label{tab:survey}
    \begin{tabular}{p{0.01\textwidth} p{0.90\textwidth}}
        \toprule
        \num{1}. & When you choose a reviewer, how much is it a conscious decision, and how much is it simply a habit for this kind of code change? \\
        \num{2}. & Why do you think more experienced authors tend to use group reviews less?\\
        \num{3}. & Revisions changing more files tended to be assigned to a group, but larger stacks tended to go to an individual. What do you think explains that difference? \\
        \num{4}. & In areas like Security \textsc{PSM} or the Sidebar, why do you think individual review might work better than a group review? \\
        \num{5}. & In areas like {WebRTC} and \textsc{DOM}, what do you think makes a group review work better? \\
        \num{6}. & If you do not belong to or are not familiar with those areas, do you have any thoughts on why review groups seem to be catching more regressions than individual reviews in some components but fewer in other components? \\
        \bottomrule
    \end{tabular}
\end{table*}

\subsubsection{Assignment Analysis}
We used three models to study what factors influence the author's choice of review type.
All models use the revision group ratio as the outcome variable and include the same set of predictors covering metrics such as author characteristics, author experience, revision effort, and bug context.
We standardized continuous predictors before fitting and checked the Variance Inflation Factor (\textsc{VIF}) for each predictor to detect multicollinearity~\cite{vatcheva2016multicollinearity}.
We excluded author trust status because it was highly correlated with staff status and did not add useful information.
We also dropped the changeset count because it was highly correlated with the number of files modified and lines of code changed.

The first model is an Ordinary Least Squares (\textsc{OLS}) linear regression~\cite{wooditch2021ordinary} on the full assignment dataset (\Cref{tab:assignment_models}, Model 1), with standard errors clustered at the author level since revisions from the same author are not independent.

An additional \textsc{OLS} model (\Cref{tab:assignment_models}, Model 2) was fitted on a subset of authors submitting their first revision in the dataset, excluding the author review history since it cannot be computed for authors with no prior review requests.
This model aims to understand what influences review type choice when no personal habits have developed.

Finally, we fit a panel model~\cite{halaby2004panel} with author- and time-fixed effects (\Cref{tab:assignment_models}, Model 3).
By absorbing stable author-level tendencies through the fixed effects, the model identifies the effect of each predictor from within-author variation over time rather than from differences between authors.
This means the results reflect how the same author's review-type choice changes with revision characteristics, making it a stronger test of the associations found in the \textsc{OLS}.
For this analysis, we require authors to have at least ten revisions and some variation in their group review ratio for the model to learn from.

\subsubsection{Regression Analysis}
We use four approaches to study the effect of review type on regression likelihood.
The outcome in all models is whether a revision introduced regression.
First, we fit a binary logistic regression (\Cref{tab:regression_models}, Model 1) with revision and author characteristics as controls and standard errors clustered at the author level, since revisions from the same author are not independent.
This gives a baseline estimate of the association between group review usage and regression likelihood.

Second, we fit two panel models (\Cref{tab:regression_models}, Model 2 and Model 3) with fixed effects at the component and author level, respectively.
Both models use the continuous group ratio as the treatment variable and only analyze entities with at least ten revisions and some variation in their group review ratio.
The fixed effects absorb stable differences between entities, so the effect of review type is estimated from within-entity variation over time.
This reduces the risk that the results reflect the fact that some components or authors tend to introduce more regressions regardless of how their code is reviewed.

Finally, we used a doubly robust estimator~\cite{baird2026firms} to estimate the causal effect of individual versus group review assignment strategy on regression risk, accounting for factors known to influence regressions.
The estimator fits separate outcome regression models for individual and group review strategy and combines their predictions with propensity-weighted residual corrections to estimate the average treatment effect.
Under standard causal assumptions, the estimate is consistent if either the outcome models or the propensity score model is correctly specified~\cite{funk2011doubly}.
As the estimator requires a binary treatment variable, we classified revisions as group-reviewed if at least one group reviewer formally responded, and as individually reviewed otherwise.

\subsection{Survey}
We solicited survey responses from carefully curated software professionals at Mozilla Firefox to complement our statistical analysis with developers' lived experience.
We selected participants based on experience and contributions to components of interest.
To anchor the discussion, we presented the professionals with key insights, followed by three generic and three specific questions.
The generic questions asked about professionals' approach to selecting reviewers, whether that approach changes with experience, and the role of revision characteristics.
The specific questions inquired about review practices linked to specific components.
Refer to \Cref{tab:survey} for the list of questions.

\section{Results}
\label{sec:4}

\subsection{RQ1: Choice of Reviewer Type}

\begin{table}[h!]
    \centering
    \caption{Coefficient estimates for the revision group review ratio across the three assignment models.
    Model 1 is \textsc{OLS} on the full assignment dataset;
    Model 2 is \textsc{OLS} on a subset of authors' first revisions;
    Model 3 is an author- and time fixed-effects panel model.}
    \label{tab:assignment_models}
    \begin{tabular}{lccc}
        \toprule
         & Model 1 & Model 2 & Model 3 \\

        \midrule
        $R^2$ & \num{0.310} & \num{0.196} & \num{0.049}\textsuperscript{within} \\
        Adj. $R^2$ & \num{0.309} & \num{0.173} & -- \\
        $N$ & \num{35339} & \num{631} & \num{37030} \\
        Fixed effects & -- & -- & Author, Time \\

        \midrule
        \multicolumn{4}{l}{\textit{Review type history}} \\
        Author prior group ratio & \num{0.930}*** & -- & \num{0.436}*** \\
        Comp. prior group ratio & -- & \num{0.685}*** & -- \\

        \midrule
        \multicolumn{4}{l}{\textit{Author characteristics}} \\
        Author is staff & n.s. & n.s. & -- \\
        Author is new & n.s. & n.s. & -- \\
        Author is trusted & excl. & excl. & excl. \\

        \midrule
        \multicolumn{4}{l}{\textit{Author experience}} \\
        Author accepted revisions & \num{-0.014}** & -- & n.s. \\
        Author abandoned revisions & n.s. & -- & n.s. \\
        File familiarity (ratio) & \num{0.018}** & \num{0.114}** & \num{0.019}* \\
        File familiarity (avg.) & \num{0.012}** & \num{-0.071}** & \num{0.011}* \\

        \midrule
        \multicolumn{4}{l}{\textit{Revision effort}} \\
        Stack size & \num{-0.016}*** & n.s. & \num{-0.019}*** \\
        Number of diffs & n.s. & n.s. & n.s. \\
        Files modified & \num{0.029}*** & n.s. & \num{0.036}*** \\
        Changeset count & excl. & excl. & excl. \\
        LOC added & n.s. & n.s. & n.s. \\
        LOC removed & n.s. & n.s. & n.s. \\
        Total comments & \num{-0.013}*** & n.s. & \num{-0.012}** \\

        \midrule
        \multicolumn{4}{l}{\textit{Bug context}} \\
        Bug comment count & \num{0.020}*** & n.s. & \num{0.026}*** \\
        Fixes regression & \num{-0.015}* & n.s. & n.s. \\
        Bug type task & n.s. & n.s. & n.s. \\
        Bug type enhancement & n.s. & n.s. & n.s. \\

        \midrule
        \multicolumn{4}{l}{\textit{Component history}} \\
        Comp. defect count & n.s. & \num{0.043}* & n.s. \\
        Comp. regression count & n.s. & \num{-0.048}** & n.s. \\

        \bottomrule
    \end{tabular}

    \vspace{0.3em}
    \raggedright\scriptsize
    \textbf{n.s.} $p \geq .05$; \textbf{*} $p<.05$; \textbf{**} $p<.01$; \textbf{***} $p<0.001$; \textbf{excl.} excluded based on \textsc{VIF} analysis; \textbf{--} not included in the model.
\end{table}

\Cref{tab:assignment_models} reports the coefficients of the models used in the assignment analysis.
We used a \textsc{VIF} threshold of \num{10}~\cite{vatcheva2016multicollinearity}, since a stricter threshold would have removed predictors essential for testing the hypotheses, such as previous author group ratio (\num{6.86}), author staff status (\num{8.05}) and the ratio of previously seen files (\num{7.28}).
The $R^2$ of \num{0.310} for {Model 1} and \num{0.196} for {Model 2} fall within the range reported by McIntosh et al.~\cite{mcintosh2014impact} for similar models (\num{0.19}--\num{0.40}).
They also exceed the \num{0.10} threshold generally considered acceptable in social sciences research~\cite{ozili2023acceptable}, where the focus is more on finding relationships than predicting outcomes.
In {Model 3}, the between $R^2$ (\num{0.709}) is much higher than the within $R^2$ (\num{0.049}), suggesting most variation in group ratio comes from stable differences between authors rather than changes in an author's behavior over time.

The results suggest that authors prefer the same review type that they used in the past.
An author's prior use of group review is by far the strongest predictor of their current choice (\num{0.930} from Model 1), remaining significant after fixed effects (\num{0.436} from Model 3).
A component's history plays the same role for authors with no prior track record (\num{0.685} from Model 2).

Since the preferred choice of reviewer type reflects in historical use, it is important to understand whether revisions that receive group review are also the ones that would benefit most.
We explore this in the next subsection.

Meanwhile, this finding also raises the question of whether the preference for a review type also extends to scenarios in which a regression needs fixing.
We conducted an additional analysis exploring the link between regression-causing revisions and their fix in the bug tracker.
The answer depends on the author.

\begin{figure}[h!]
    \centering
    \includegraphics[width=\columnwidth]{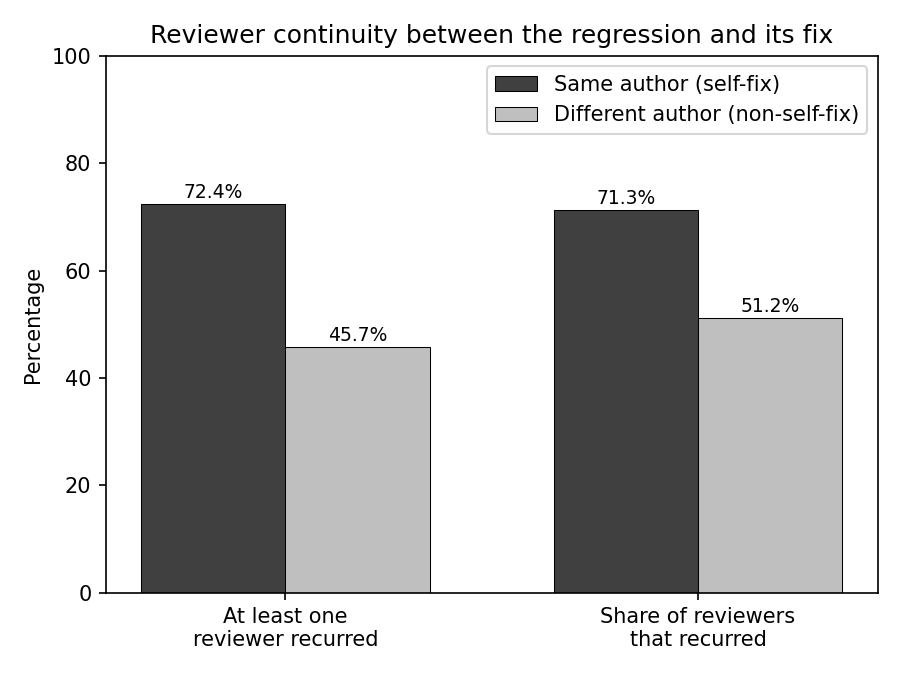}
    \caption{Proportion of recurring reviewers between regression-causing revisions and their fixes, split by author identity.}
    \label{fig:recur}
\end{figure}

\Cref{fig:recur} shows that when the original author returns to fix their regression, at least one reviewer recurs in \qty{72.4}{\percent} of pairs, and when recurrence happens, \qty{71.3}{\percent} of the fix's reviewers were also reviewers on the original revision.
Once a different author takes over the fix, recurrence drops to \qty{45.7}{\percent}, and recurring reviewers to \qty{51.2}{\percent}.
This suggests that continuity comes from the author rather than the code.
A regression's history does not appear to guide who reviews its fix.
Instead, the fixing author's own pattern matters, regardless of who has the most context on what went wrong.

Besides, a few revision-specific characteristics influence reviewer-type choice.
Revisions spanning more files are more likely to be assigned to a group (\num{0.029}, \num{0.036}), suggesting that authors seek broader input for changes that affect a larger portion of the codebase.
Stack size shows the opposite association (\num{-0.016}, \num{-0.019}), potentially because larger stacks require clearly defined review responsibilities, which may be easier to establish with an individual reviewer than with a group.
Further, revisions with more discussion, as inferred from comment count, are less likely to be associated with group reviews (\num{-0.013}, \num{-0.012}).
A potential explanation might be that refactoring changes, which are small but frequent, tend to go to groups due to Phabricator rules engine routing.
These small changes usually are approved without comments, e.g., one of the developers mentioned that \say{mechanic changes like linting or renaming that touch many files mostly go to groups.}

\begin{findingbox} {RQ1 Finding}
The reviewer assignment strategy is largely a function of historical preference.
An author's prior use of group review, and for a first-time author, the component's history of group review, is a far stronger predictor of group review use than any revision characteristic.
\end{findingbox}

\subsection{RQ2: Effect of Reviewer Assignment Strategy on Regression Likelihood}

\begin{table*}[h!]
    \centering
    \caption{Coefficient estimates for the likelihood of a revision causing a regression across three models. Model 1 is a logistic regression on the full regression dataset; Model 2 is a component- and time-fixed-effects panel model; Model 3 is an author- and time-fixed-effects panel model.}
    \label{tab:regression_models}
    \begin{tabular}{lccc}
        \toprule
        & Model 1 & Model 2 & Model 3 \\

        \midrule
        $R^2$ & \num{0.163}\textsuperscript{pseudo} & \num{0.126}\textsuperscript{within} & 0.127\textsuperscript{within} \\
        $N$ & \num{33515} & \num{33068} & \num{32361} \\
        Fixed effects & -- & Component, Time & Author, Time \\

        \midrule
        \multicolumn{4}{l}{\textit{Group review usage}} \\
        Actions group ratio & \num{-0.316}* & \num{-0.060}** & \num{-0.062}*** \\

        \midrule
        \multicolumn{4}{l}{\textit{Revision effort}} \\
        Stack size & \num{0.336}*** & \num{0.068}*** & \num{0.076}*** \\
        Number of diffs & \num{0.264}*** & \num{0.040}*** & \num{0.042}*** \\
        Files modified & \num{0.142}*** & \num{0.021}*** & \num{0.022}*** \\
        Changeset count & excl. & excl. & excl. \\
        LOC added & n.s. & n.s. & n.s. \\
        LOC removed & \num{0.102}* & \num{0.013}** & n.s. \\
        Total comments & \num{0.140}** & \num{0.017}** & \num{0.018}*** \\

        \midrule
        \multicolumn{4}{l}{\textit{Author experience}} \\
        Author accepted revisions & n.s. & \num{0.023}*** & \num{0.031}* \\
        Author abandoned revisions & n.s. & n.s. & n.s. \\
        File familiarity (ratio) & n.s. & n.s. & n.s. \\
        File familiarity (avg.) & n.s. & n.s. & n.s. \\

        \midrule
        \multicolumn{4}{l}{\textit{Component history}} \\
        Comp. defect count & \num{-0.514}*** & n.s. & \num{-0.066}*** \\
        Comp. regression count & \num{0.547}*** & \num{0.058}* & \num{0.072}*** \\
        Fixes regression & n.s. & n.s. & \num{-0.023}* \\

        \midrule
        \multicolumn{4}{l}{\textit{Bug context}} \\
        Bug comment count & \num{0.394}*** & \num{0.051}*** & \num{0.047}*** \\
        Bug type task & n.s. & n.s. & n.s. \\
        Bug type enhancement & n.s. & \num{0.057}*** & \num{0.042}** \\

        \midrule
        \multicolumn{4}{l}{\textit{Reviewer factors}} \\
        Reviewer assigned & excl. & excl. & excl. \\
        Reviewer completed & excl. & excl. & excl. \\
        Reviewer comments & \num{-0.290}*** & \num{-0.017}* & \num{-0.022}*** \\
        Reviewer file familiarity (ratio) & n.s. & n.s. & n.s. \\
        Reviewer file familiarity (avg.) & \num{0.071}* & n.s. & \num{0.006}* \\
        Reviewer pending & n.s. & \num{0.026}*** & \num{0.033}*** \\
        Collaboration accepted & \num{-0.139}* & \num{-0.013}*** & \num{-0.008}* \\
        Collaboration rejected & n.s. & n.s. & n.s. \\

        \bottomrule
    \end{tabular}

    \vspace{0.3em}
    \raggedright\scriptsize
    \textbf{n.s.} $p \geq .05$; \textbf{*} $p<.05$; \textbf{**} $p<.01$; \textbf{***} $p<.001$; \textbf{excl.} excluded due to high correlation with other reviewer activity metrics; \textbf{--} not included in the model.
\end{table*}

\Cref{tab:regression_models} reports the regression coefficients.
Model 1 is a logistic regression on the full regression dataset with a pseudo $R^2$ of \num{0.163}.
Models 2 and 3 are panel models with component/author and time fixed effects, restricted to entities with at least ten revisions and some variation in their group ratio.
Both have a within $R^2$ around \num{0.126}, higher than the assignment panel model, suggesting that revision-level characteristics meaningfully explain regression risk.
Further, the F-test in Models 2 and 3 is statistically significant ($p < .001$), supporting our choice to use author and component as fixed effects.
We used a \textsc{VIF} threshold of \num{10} for Model 1, with the highest values found for the fraction of revision files worked in the past measured as author\_file\_seen\_ratio (\num{5.73}) and reviewer pending (\num{4.66}).

The results suggest that group review is associated with a lower likelihood of regression, with the group ratio coefficient negative and significant across all three models (\num{-0.316}, \num{-0.060}, \num{-0.062}), even after accounting for other factors that might explain the difference.
The doubly robust estimator gives an average treatment effect of \num{-0.049}, with a \qty{95}{\percent} bootstrap confidence interval of (\num{-0.089}, \num{-0.019}).
This means that revisions with at least one group reviewer response have, on average, about a five percentage points lower chance of causing a regression than revisions reviewed only by individual reviewers, consistent with the other three models.

\begin{figure}[h!]
    \centering
    \includegraphics[width=\columnwidth]{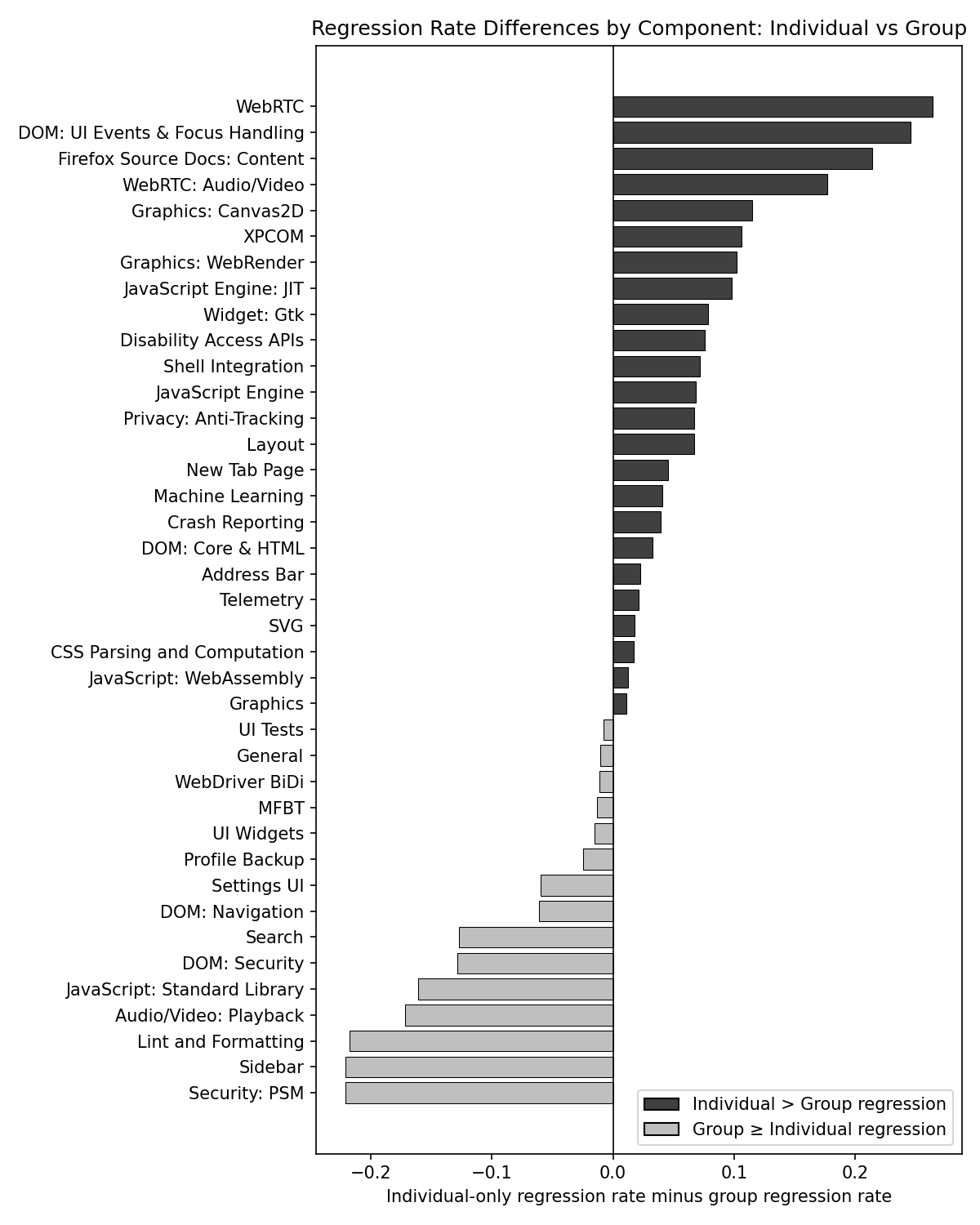}
    \caption{Difference in regression rate between individual-only and group-reviewed revisions across \num{39} components with sufficient data.}
    \label{fig:regr}
\end{figure}

This association holds across the codebase, but it is worth examining whether it holds for every area.
\Cref{fig:regr} shows the difference in regression rate between individual-only revisions and revisions with at least one group reviewer response for each of the \num{39} components with enough data in both categories.
While \num{25} components follow the overall pattern, \num{14} show the opposite, suggesting that in some components other factors matter more than the review assignment type.
A possible explanation might be that some components have only a few highly specialized experts to identify the risks associated with changes, which are missed when the review is assigned to the group instead.

Other factors suggest that regression risk depends on both the nature of the change and the quality of the review interaction.
Larger changes and components with a history of regressions are associated with higher risk (e.g., stack size: \num{0.336}, \num{0.068}, \num{0.076}; component regression count: \num{0.547}, \num{0.058}, \num{0.072}), reflecting that certain parts of the codebase are more vulnerable regardless of the review strategy adopted.
On the reviewer side, comment engagement (\num{-0.290}, \num{-0.017}, \num{-0.022}) and prior collaboration with the author (\num{-0.139}, \num{-0.013}, \num{-0.008}) stand out as more important than how familiar the reviewer is with the files being changed.
This is an interesting finding given that most of the reviewer recommendation literature focuses on matching reviewers to files based on prior experience.
 However, a higher workload is associated with higher regression risk (\num{0.026}, \num{0.033}), indicating that an overloaded reviewer can negatively affect the outcome.

\begin{findingbox} {RQ2 Finding}
    Group review is associated with fewer regressions, with revisions involving at least one group showing an average risk about five percentage points lower.
    However, the benefit does not hold across all components, with some still showing better outcomes when using individual reviews.
\end{findingbox}

\subsection{Survey responses}

We contacted software developers through a message in a channel in Mozilla's internal chat system that includes \num{254} developers.
Six developers initially responded to our survey.
In parallel, we individually reached out to three developers familiar with components that showed interesting differences in regression rates between individual and group reviews (Security \textsc{PSM}, Sidebar, {WebRTC}, and \textsc{DOM}).
Since the initial answers came from  experienced developers, we also reached out to the less experienced developers suggested by the first cohort.

The survey responses (Q1, Q2) suggest that developers' choice between individual and group review is often a deliberate decision (all responses) influenced by code ownership, expertise, patch complexity, and practical considerations.
Developers who know who owns or is most familiar with a piece of code, often through prior experience, tend to request an individual review.
For example, R2 says that \say{if it's code I'm often working on, I usually know the right person to ask for review.}
In contrast, group review is more likely when the appropriate reviewer is unknown, or when the patch does not require a specific individual's expertise (three responses).
Some respondents described assigning simple patches to junior developers and complex patches to senior developers.
In contrast, others rely on familiar \say{go-to} reviewers for particular areas or consult Git history to identify relevant expertise.

Respondents expressed contrasting views on the effectiveness of group review.
Some argued that group requests are more likely to be ignored because responsibility is diffused (only one response).
Others rotate reviews to spread the workload (one response).
Some respondents described combining the two approaches by requesting group review for visibility while explicitly involving a known expert (one response).
Finally, the responses highlighted organizational and practical factors: some components have predefined group reviewers, eliminating the need for an explicit choice.
At the same time, other developers consider reviewer workload and opportunities for knowledge sharing when assigning reviews.
Although some respondents preferred group review whenever possible (one response), the responses indicate that reviewer selection depends on context rather than a uniform preference for either approach.

The survey responses suggest that the observed differences between revisions that change more files assigned to groups versus larger patch stacks assigned to individuals (Q3) may stem from differences in both the nature of the changes and reviewer-assignment mechanisms.
Revisions touching multiple files often trigger automated rules that assign relevant review groups, particularly for (R9) \say{mechanical changes, such as renaming or refactoring, or changes spanning multiple components and areas of expertise.}

In contrast, larger patch stacks often include related changes that implement a feature or resolve an issue.
Respondents explained that assigning the stack to a single individual lets the reviewer retain context across patches, understand dependencies between changes, and spot issues that might be overlooked if patches were reviewed independently.

Individual assignment may also reflect targeted expertise or prior involvement, such as when a reviewer has already \say{discussed the change} (R9) with the author or helped guide its development.
However, these explanations are not universal: some respondents reported assigning larger stacks to groups, and automated rules or particular types of changes may influence the observed pattern.
Overall, the responses suggest that the distinction reflects a combination of automated assignment practices, change characteristics, and the value of maintaining review continuity across related patches, rather than a simple preference based on file count or stack size alone.

The survey responses suggest that the relative effectiveness of individual and group reviews depends on how expertise is distributed and the nature of the changes.
Individual review may be more effective when knowledge and historical context are concentrated among specific developers, as reported for Security PSM and the Sidebar (Q4).
Conversely, group review may help when changes span multiple technical areas and require diverse expertise, as in {WebRTC} and \textsc{DOM}, where experienced reviewers can offer complementary perspectives (Q5).
However, respondents cautioned that these patterns may also reflect differences in contributor numbers, reviewer experience, engagement, and assignment practices, rather than an inherent advantage of either review approach.

\section{Discussion}
\label{sec:5}
\subsection{Implications for Reviewer Assignment}
Our findings show that reviewer assignment is strongly influenced by historical practices, raising the question of whether assignment choices always reflect the needs of a specific revision.
Survey responses suggest that developers often rely on established relationships and knowledge of code ownership to identify suitable individual reviewers.
While this can help match revisions with relevant expertise, it may also reinforce existing choices even when another reviewer would be a better fit (e.g., due to excessive workload on experts).
Group review offers an alternative: by allowing members to respond based on their expertise and availability, it may improve the match between a revision and its eventual reviewer.
However, group review is not necessarily preferable in every situation, particularly when a specific reviewer holds essential contextual knowledge.
These findings suggest that making developers aware of history-driven assignment patterns could encourage more deliberate choices between individual and group review.

\subsection{Context-dependent Effectiveness of Reviewer Types}
Although group review is associated with lower regression risk overall, individual review has lower estimated regression risk in \num{14} of the \num{39} components.
This variation suggests that the relationship between reviewer type and regression risk depends on the component context.
Survey responses offer possible explanations: individual review may be more effective when expertise and historical context are concentrated among specific developers, whereas group review may be advantageous for changes spanning multiple technical areas that benefit from complementary expertise.
Differences in reviewer experience, engagement, and assignment practices may also contribute to these patterns. These explanations remain hypotheses rather than established mechanisms.
They highlight why group review should not be treated as universally safer.
Instead, understanding which components and changes benefit from each approach could support more context-sensitive reviewer assignment.

\subsection{Future Work}
Future work should investigate the characteristics of components in which group or individual review is associated with lower regression risk, helping translate the overall findings into more actionable assignment guidance.
Replicating the analysis across other Mozilla projects and open- and closed-source projects would also establish how generalizable the findings are across different review practices and organizational settings.

Further research could distinguish individual, standard group, and rotating group review.
Because rotating group reviews were rare in our dataset, we combined them with standard group reviews.
However, rotating group review may offer different trade-offs in accountability, workload distribution, and reviewer expertise, warranting separate investigation as more data becomes available.
Finally, examining outcomes beyond regressions, including maintainability and security, would provide a broader understanding of how reviewer assignment relates to software quality.

\section{Threats to Validity}
\label{sec:6}

\paragraph{Construct validity} Regressions are only one measure of review effectiveness.
A regression flag does not capture characteristics such as maintainability, security, and readability.
A revision with no regression might still contain problems the review did not catch.
A second concern is how we identified the reviewer for group requests.
Because these requests are assigned to a group rather than a specific person, we inferred the reviewer from the transaction log by identifying who accepted or rejected the revision on the group's behalf.
This approach does not capture members who contributed to the discussion without formally responding.

\paragraph{Internal validity} The author chooses the review type rather than assigning it at random, making it difficult to separate its effect from other differences between revisions.
The models control for a range of revision, author, reviewer, and component characteristics, but unmeasured factors could still explain part of the results.
As a result, interpret the findings as associations, not as evidence of an effect of the assignment decision.

\paragraph{External validity} The study is based on a single project, which means the findings might not extend to codebases with different review practices or team structures.
The metrics also depend on Phabricator and Bugzilla, which makes them harder to reproduce in projects that use other tools.

\section{Conclusion}
\label{sec:7}

This study investigates what drives the choice between individual and group review in Mozilla Firefox and how this choice relates to regression risk.
Our findings show that review assignment is strongly predicted by authors' past practices, while component-level history plays a similar role for first-time authors.
Survey responses suggest that these patterns reflect developers' deliberate choice and contextual factors, including automated group matching.

Group review remains associated with approximately five percentage points lower regression risk after controlling for revision, author, reviewer, and component characteristics.
However, group review is not uniformly beneficial, as these results do not apply to \num{14} out of \num{39} components.
These findings highlight the importance of accounting for review assignment practices when evaluating code review outcomes and understanding when and why teams adopt group review.

\section*{Acknowledgment}

The authors used Grammarly's \textsc{AI} features and suggestions from the Overleaf \LaTeX\ editor to edit and proofread the final manuscript.
Human authors meticulously edited, reviewed, and verified all final outputs.

\bibliographystyle{IEEEtran}
\balance
\bibliography{who-reviews}

\begin{thebibliography}{10}
\providecommand{\url}[1]{#1}
\csname url@samestyle\endcsname
\providecommand{\newblock}{\relax}
\providecommand{\bibinfo}[2]{#2}
\providecommand{\BIBentrySTDinterwordspacing}{\spaceskip=0pt\relax}
\providecommand{\BIBentryALTinterwordstretchfactor}{4}
\providecommand{\BIBentryALTinterwordspacing}{\spaceskip=\fontdimen2\font plus
\BIBentryALTinterwordstretchfactor\fontdimen3\font minus \fontdimen4\font\relax}
\providecommand{\BIBforeignlanguage}[2]{{%
\expandafter\ifx\csname l@#1\endcsname\relax
\typeout{** WARNING: IEEEtran.bst: No hyphenation pattern has been}%
\typeout{** loaded for the language `#1'. Using the pattern for}%
\typeout{** the default language instead.}%
\else
\language=\csname l@#1\endcsname
\fi
#2}}
\providecommand{\BIBdecl}{\relax}
\BIBdecl

\bibitem{sadowski2018modern}
\BIBentryALTinterwordspacing
C.~Sadowski, E.~S{\"o}derberg, L.~Church, M.~Sipko, and A.~Bacchelli, ``{Modern} {code} {review:} {A} {case} {study} {at} {Google},'' in \emph{Proceedings of the 40th International Conference on Software Engineering: Software Engineering in Practice}, 2018, pp. 181--190, accessed: 2026-10-18. [Online]. Available: \url{https://doi.org/10.1145/3183519.3183525}
\BIBentrySTDinterwordspacing

\bibitem{bacchelli2013expectations}
\BIBentryALTinterwordspacing
A.~Bacchelli and C.~Bird, ``{Expectations,} {outcomes,} {and} {challenges} {of} {modern} {code} {review},'' in \emph{2013 35th International Conference on Software Engineering (ICSE)}.\hskip 1em plus 0.5em minus 0.4em\relax IEEE, 2013, pp. 712--721, accessed: 2026-10-18. [Online]. Available: \url{https://doi.org/10.1109/ICSE.2013.6606617}
\BIBentrySTDinterwordspacing

\bibitem{baysal2013influence}
\BIBentryALTinterwordspacing
O.~Baysal, O.~Kononenko, R.~Holmes, and M.~W. Godfrey, ``{The} {influence} {of} {non-technical} {factors} {on} {code} {review},'' in \emph{2013 20th Working Conference on Reverse Engineering (WCRE)}.\hskip 1em plus 0.5em minus 0.4em\relax IEEE, 2013, pp. 122--131, accessed: 2026-10-18. [Online]. Available: \url{https://doi.org/10.1109/WCRE.2013.6671287}
\BIBentrySTDinterwordspacing

\bibitem{baum2016factors}
\BIBentryALTinterwordspacing
T.~Baum, O.~Liskin, K.~Niklas, and K.~Schneider, ``{Factors} {influencing} {code} {review} {processes} {in} {industry},'' in \emph{Proceedings of the 2016 24th ACM SIGSOFT International Symposium on Foundations of Software Engineering}, 2016, pp. 85--96, accessed: 2026-10-18. [Online]. Available: \url{https://doi.org/10.1145/2950290.2950323}
\BIBentrySTDinterwordspacing

\bibitem{fatima2019individual}
\BIBentryALTinterwordspacing
N.~Fatima, S.~Nazir, and S.~Chuprat, ``{Individual,} {Social} {and} {Personnel} {Factors} {Influencing} {Modern} {Code} {Review} {Process},'' in \emph{2019 IEEE Conference on Open Systems (ICOS)}.\hskip 1em plus 0.5em minus 0.4em\relax IEEE, 2019, pp. 40--45, accessed: 2026-10-18. [Online]. Available: \url{https://doi.org/10.1109/ICOS47562.2019.8975708}
\BIBentrySTDinterwordspacing

\bibitem{chouchen2021whoreview}
\BIBentryALTinterwordspacing
M.~Chouchen, A.~Ouni, M.~W. Mkaouer, R.~G. Kula, and K.~Inoue, ``{WhoReview:} {A} {multi-objective} {search-based} {approach} {for} {code} {reviewers} {recommendation} {in} {modern} {code} {review},'' \emph{Applied Soft Computing}, vol. 100, p. 106908, 2021, accessed: 2026-10-18. [Online]. Available: \url{https://doi.org/10.1016/j.asoc.2020.106908}
\BIBentrySTDinterwordspacing

\bibitem{asthana2019whodo}
\BIBentryALTinterwordspacing
S.~Asthana, R.~Kumar, R.~Bhagwan, C.~Bird, C.~Bansal, C.~Maddila, S.~Mehta, and B.~Ashok, ``{Whodo:} {automating} {reviewer} {suggestions} {at} {scale},'' in \emph{Proceedings of the 2019 27th ACM Joint Meeting on European Software Engineering Conference and Symposium on the Foundations of Software Engineering}, 2019, pp. 937--945, accessed: 2026-10-18. [Online]. Available: \url{https://doi.org/10.1145/3338906.3340449}
\BIBentrySTDinterwordspacing

\bibitem{thongtanunam2015should}
\BIBentryALTinterwordspacing
P.~Thongtanunam, C.~Tantithamthavorn, R.~G. Kula, N.~Yoshida, H.~Iida, and K.-i. Matsumoto, ``{Who} {should} {review} {my} {code?} {A} {file} {location-based} {code-reviewer} {recommendation} {approach} {for} {Modern} {Code} {Review},'' in \emph{2015 IEEE 22nd International Conference on Software Analysis, Evolution, and Reengineering (SANER)}.\hskip 1em plus 0.5em minus 0.4em\relax IEEE, 2015, pp. 141--150, accessed: 2026-10-18. [Online]. Available: \url{https://doi.org/10.1109/SANER.2015.7081824}
\BIBentrySTDinterwordspacing

\bibitem{kucera2026group}
\BIBentryALTinterwordspacing
M.~Ku{\v c}era, M.~Castelluccio, D.~Feitosa, and A.~Rastogi, ``{Group} versus {Individual} {Review} {Requests:} {Tradeoffs} in {Speed} and {Quality} at {Mozilla} {Firefox},'' in \emph{Proceedings of the IEEE/ACM 48th International Conference on Software Engineering: Software Engineering in Practice}, ser. ICSE-SEIP '26.\hskip 1em plus 0.5em minus 0.4em\relax New York, NY, USA: Association for Computing Machinery, 2026, pp. 463--473, accessed: 2026-10-18. [Online]. Available: \url{https://doi.org/10.1145/3786583.3786888}
\BIBentrySTDinterwordspacing

\bibitem{phabricatorwiki}
\BIBentryALTinterwordspacing
{Mozilla Project}, ``Phabricator,'' Aug. 2025, accessed: 2026-10-18. [Online]. Available: \url{https://wiki.mozilla.org/Phabricator}
\BIBentrySTDinterwordspacing

\bibitem{bugzillaguide}
\BIBentryALTinterwordspacing
------, ``{Bugzilla@Mozilla},'' 2026, accessed: 2026-10-18. [Online]. Available: \url{https://bugzilla.mozilla.org/}
\BIBentrySTDinterwordspacing

\bibitem{replicationpackage}
\BIBentryALTinterwordspacing
M.~D. Homescu, ``{Review} {Assignment} {Dynamics} {at} {Mozilla},'' Oct. 2026, accessed: 2026-10-21. [Online]. Available: \url{https://zenodo.org/records/23527093}
\BIBentrySTDinterwordspacing

\bibitem{phabricatorguide}
\BIBentryALTinterwordspacing
{Mozilla Project}, ``{Mozilla} {Phabricator} {User} {Guide},'' 2026, accessed: 2026-10-18. [Online]. Available: \url{https://moz-conduit.readthedocs.io/en/latest/phabricator-user.html}
\BIBentrySTDinterwordspacing

\bibitem{transactions}
\BIBentryALTinterwordspacing
{Phacility}, ``{API} {Method:} {transaction.search},'' 2026, accessed: 2026-10-18. [Online]. Available: \url{https://secure.phabricator.com/conduit/method/transaction.search/}
\BIBentrySTDinterwordspacing

\bibitem{reviews}
\BIBentryALTinterwordspacing
{Mozilla Project}, ``{Working} {on} {Firefox},'' 2026, accessed: 2026-10-18. [Online]. Available: \url{https://firefox-source-docs.mozilla.org/contributing/reviews.html}
\BIBentrySTDinterwordspacing

\bibitem{mozilla2026rotation}
\BIBentryALTinterwordspacing
------, ``{Phabricator/ReviewerRotation},'' Sep. 2026, accessed: 2026-10-18. [Online]. Available: \url{https://wiki.mozilla.org/Phabricator/ReviewerRotation}
\BIBentrySTDinterwordspacing

\bibitem{firefoxbugs}
\BIBentryALTinterwordspacing
------, ``{Bug} {Handling},'' 2026, accessed: 2026-10-18. [Online]. Available: \url{https://firefox-source-docs.mozilla.org/bug-mgmt/index.html}
\BIBentrySTDinterwordspacing

\bibitem{regressions}
\BIBentryALTinterwordspacing
------, ``{Bug} {Handling},'' 2026, accessed: 2026-10-18. [Online]. Available: \url{https://firefox-source-docs.mozilla.org/bug-mgmt/processes/regressions.html}
\BIBentrySTDinterwordspacing

\bibitem{fejzer2018profile}
\BIBentryALTinterwordspacing
M.~Fejzer, P.~Przymus, and K.~Stencel, ``{Profile} {based} {recommendation} {of} {code} {reviewers},'' \emph{Journal of Intelligent Information Systems}, vol.~50, no.~3, pp. 597--619, 2018, accessed: 2026-10-18. [Online]. Available: \url{https://doi.org/10.1007/s10844-017-0484-1}
\BIBentrySTDinterwordspacing

\bibitem{zanjani2015automatically}
\BIBentryALTinterwordspacing
M.~B. Zanjani, H.~Kagdi, and C.~Bird, ``{Automatically} {Recommending} {Peer} {Reviewers} {in} {Modern} {Code} {Review},'' \emph{IEEE Transactions on Software Engineering}, vol.~42, no.~6, pp. 530--543, 2015, accessed: 2026-10-18. [Online]. Available: \url{https://doi.org/10.1109/TSE.2015.2500238}
\BIBentrySTDinterwordspacing

\bibitem{xia2015should}
\BIBentryALTinterwordspacing
X.~Xia, D.~Lo, X.~Wang, and X.~Yang, ``{Who} {should} {review} {this} {change?:} {Putting} {text} {and} {file} {location} {analyses} {together} {for} {more} {accurate} {recommendations},'' in \emph{2015 IEEE International Conference on Software Maintenance and Evolution (ICSME)}.\hskip 1em plus 0.5em minus 0.4em\relax IEEE, 2015, pp. 261--270, accessed: 2026-10-18. [Online]. Available: \url{https://doi.org/10.1109/ICSM.2015.7332472}
\BIBentrySTDinterwordspacing

\bibitem{ouni2016search}
\BIBentryALTinterwordspacing
A.~Ouni, R.~G. Kula, and K.~Inoue, ``{Search-Based} {Peer} {Reviewers} {Recommendation} {in} {Modern} {Code} {Review},'' in \emph{2016 IEEE International Conference on Software Maintenance and Evolution (ICSME)}.\hskip 1em plus 0.5em minus 0.4em\relax IEEE, 2016, pp. 367--377, accessed: 2026-10-18. [Online]. Available: \url{https://doi.org/10.1109/ICSME.2016.65}
\BIBentrySTDinterwordspacing

\bibitem{rigby2011understanding}
\BIBentryALTinterwordspacing
P.~C. Rigby and M.-A. Storey, ``{Understanding} {broadcast} {based} {peer} {review} {on} {open} {source} {software} {projects},'' in \emph{Proceedings of the 33rd International Conference on Software Engineering}, 2011, pp. 541--550, accessed: 2026-10-18. [Online]. Available: \url{https://doi.org/10.1145/1985793.1985867}
\BIBentrySTDinterwordspacing

\bibitem{da2016framework}
\BIBentryALTinterwordspacing
D.~A. Da~Costa, S.~McIntosh, W.~Shang, U.~Kulesza, R.~Coelho, and A.~E. Hassan, ``{A} {Framework} {for} {Evaluating} {the} {Results} {of} {the} {SZZ} {Approach} {for} {Identifying} {Bug-Introducing} {Changes},'' \emph{IEEE Transactions on Software Engineering}, vol.~43, no.~7, pp. 641--657, 2016, accessed: 2026-10-18. [Online]. Available: \url{https://doi.org/10.1109/TSE.2016.2616306}
\BIBentrySTDinterwordspacing

\bibitem{mcintosh2014impact}
\BIBentryALTinterwordspacing
S.~McIntosh, Y.~Kamei, B.~Adams, and A.~E. Hassan, ``{The} {impact} {of} {code} {review} {coverage} {and} {code} {review} {participation} {on} {software} {quality:} {A} {case} {study} {of} {the} {Qt,} {VTK,} {and} {ITK} {projects},'' in \emph{Proceedings of the 11th Working Conference on Mining Software Repositories}, 2014, pp. 192--201, accessed: 2026-10-18. [Online]. Available: \url{https://doi.org/10.1145/2597073.2597076}
\BIBentrySTDinterwordspacing

\bibitem{kononenko2015investigating}
\BIBentryALTinterwordspacing
O.~Kononenko, O.~Baysal, L.~Guerrouj, Y.~Cao, and M.~W. Godfrey, ``{Investigating} {code} {review} {quality:} {Do} {people} {and} {participation} {matter?}'' in \emph{2015 IEEE International Conference on Software Maintenance and Evolution (ICSME)}.\hskip 1em plus 0.5em minus 0.4em\relax IEEE, 2015, pp. 111--120, accessed: 2026-10-18. [Online]. Available: \url{https://doi.org/10.1109/ICSM.2015.7332457}
\BIBentrySTDinterwordspacing

\bibitem{an2018did}
\BIBentryALTinterwordspacing
L.~An, F.~Khomh, S.~McIntosh, and M.~Castelluccio, ``{Why} {Did} {This} {Reviewed} {Code} {Crash?} {An} {Empirical} {Study} {of} {Mozilla} {Firefox},'' in \emph{2018 25th Asia-Pacific Software Engineering Conference (APSEC)}.\hskip 1em plus 0.5em minus 0.4em\relax IEEE, 2018, pp. 396--405, accessed: 2026-10-18. [Online]. Available: \url{https://doi.org/10.1109/APSEC.2018.00054}
\BIBentrySTDinterwordspacing

\bibitem{thongtanunam2015investigating}
\BIBentryALTinterwordspacing
P.~Thongtanunam, S.~McIntosh, A.~E. Hassan, and H.~Iida, ``{Investigating} {Code} {Review} {Practices} {In} {Defective} {Files:} {An} {Empirical} {Study} {of} {the} {Qt} {System},'' in \emph{2015 IEEE/ACM 12th Working Conference on Mining Software Repositories}.\hskip 1em plus 0.5em minus 0.4em\relax IEEE, 2015, pp. 168--179, accessed: 2026-10-18. [Online]. Available: \url{https://doi.org/10.1109/MSR.2015.23}
\BIBentrySTDinterwordspacing

\bibitem{thongtanunam2016revisiting}
\BIBentryALTinterwordspacing
------, ``{Revisiting} {code} {ownership} {and} {its} {relationship} {with} {software} {quality} {in} {the} {scope} {of} {modern} {code} {review},'' in \emph{Proceedings of the 38th International Conference on Software Engineering}, 2016, pp. 1039--1050, accessed: 2026-10-18. [Online]. Available: \url{https://doi.org/10.1145/2884781.2884852}
\BIBentrySTDinterwordspacing

\bibitem{thongtanunam2020review}
\BIBentryALTinterwordspacing
P.~Thongtanunam and A.~E. Hassan, ``{Review} {Dynamics} {and} {Their} {Impact} {on} {Software} {Quality},'' \emph{IEEE Transactions on Software Engineering}, vol.~47, no.~12, pp. 2698--2712, 2020, accessed: 2026-10-18. [Online]. Available: \url{https://doi.org/10.1109/TSE.2020.2964660}
\BIBentrySTDinterwordspacing

\bibitem{shimagaki2016study}
\BIBentryALTinterwordspacing
J.~Shimagaki, Y.~Kamei, S.~McIntosh, A.~E. Hassan, and N.~Ubayashi, ``{A} {study} {of} {the} {quality-impacting} {practices} {of} {modern} {code} {review} {at} {Sony} {Mobile},'' in \emph{Proceedings of the 38th International Conference on Software Engineering Companion}, 2016, pp. 212--221, accessed: 2026-10-18. [Online]. Available: \url{https://doi.org/10.1145/2889160.2889243}
\BIBentrySTDinterwordspacing

\bibitem{hernan2020causal}
\BIBentryALTinterwordspacing
M.~A. Hern{\'a}n and J.~M. Robins, \emph{{Causal} {Inference:} {What} {If}}.\hskip 1em plus 0.5em minus 0.4em\relax Boca Raton: Chapman \& Hall/CRC, 2020, accessed: 2026-10-18. [Online]. Available: \url{https://miguelhernan.org/whatifbook}
\BIBentrySTDinterwordspacing

\bibitem{facure2022causal}
\BIBentryALTinterwordspacing
M.~Facure, ``{Causal} {Inference} {for} {the} {Brave} {and} {True},'' 2023, accessed: 2026-10-18. [Online]. Available: \url{https://matheusfacure.github.io/python-causality-handbook}
\BIBentrySTDinterwordspacing

\bibitem{vatcheva2016multicollinearity}
\BIBentryALTinterwordspacing
K.~P. Vatcheva, M.~Lee, J.~B. McCormick, and M.~H. Rahbar, ``{Multicollinearity} {in} {Regression} {Analyses} {Conducted} {in} {Epidemiologic} {Studies},'' \emph{Epidemiology (Sunnyvale, Calif.)}, vol.~6, no.~2, p. 227, 2016, accessed: 2026-10-18. [Online]. Available: \url{http://doi.org/10.4172/2161-1165.1000227}
\BIBentrySTDinterwordspacing

\bibitem{wooditch2021ordinary}
\BIBentryALTinterwordspacing
A.~Wooditch, N.~J. Johnson, R.~Solymosi, J.~Medina~Ariza, and S.~Langton, ``Ordinary least squares regression,'' in \emph{{A} {Beginner's} {Guide} {to} {Statistics} {for} {Criminology} {and} {Criminal} {Justice} {Using} {R}}.\hskip 1em plus 0.5em minus 0.4em\relax Springer, 2021, pp. 245--268, accessed: 2026-10-18. [Online]. Available: \url{https://doi.org/10.1007/978-3-030-50625-4_16}
\BIBentrySTDinterwordspacing

\bibitem{halaby2004panel}
\BIBentryALTinterwordspacing
C.~N. Halaby, ``{Panel} {Models} {in} {Sociological} {Research:} {Theory} {into} {Practice},'' \emph{Annu. Rev. Sociol.}, vol.~30, no.~1, pp. 507--544, 2004, accessed: 2026-10-18. [Online]. Available: \url{https://doi.org/10.1146/annurev.soc.30.012703.110629}
\BIBentrySTDinterwordspacing

\bibitem{baird2026firms}
\BIBentryALTinterwordspacing
M.~Baird, M.~Carpanelli, B.~Xu, and K.~Xu, ``{Firms'} {GitHub} {Copilot} adoption and labor market outcomes for software engineers,'' \emph{Contemporary Economic Policy}, vol.~44, no.~4, pp. 767--788, 2026, accessed: 2026-10-18. [Online]. Available: \url{https://doi.org/10.1111/coep.70035}
\BIBentrySTDinterwordspacing

\bibitem{funk2011doubly}
\BIBentryALTinterwordspacing
M.~J. Funk, D.~Westreich, C.~Wiesen, T.~St{\"u}rmer, M.~A. Brookhart, and M.~Davidian, ``{Doubly} {Robust} {Estimation} {of} {Causal} {Effects},'' \emph{American Journal of Epidemiology}, vol. 173, no.~7, pp. 761--767, 2011, accessed: 2026-10-18. [Online]. Available: \url{https://doi.org/10.1093/aje/kwq439}
\BIBentrySTDinterwordspacing

\bibitem{ozili2023acceptable}
\BIBentryALTinterwordspacing
P.~K. Ozili, ``{The} {Acceptable} {R-square} {in} {Empirical} {Modelling} {for} {Social} {Science} {Research},'' in \emph{Social Research Methodology and Publishing Results: A Guide to Non-Native English Speakers}.\hskip 1em plus 0.5em minus 0.4em\relax IGI Global Scientific Publishing, 2023, pp. 134--143, accessed: 2026-10-18. [Online]. Available: \url{https://doi.org/10.4018/978-1-6684-6859-3.ch009}
\BIBentrySTDinterwordspacing

\end{thebibliography}

\end{document}